\documentclass[aps,prb,reprint,superscriptaddress,amsmath,amssymb]{revtex4-2}

\usepackage{graphicx}
\usepackage{multirow}
\usepackage{array}
\usepackage{booktabs}
\usepackage[T1]{fontenc}
\usepackage[utf8]{inputenc}
\usepackage[colorlinks=true,allcolors=blue]{hyperref}

\begin{document}

\title{Thermal Size Effects in GaN High-Electron-Mobility Transistors Under Localized Heating: A Multiscale Phonon Transport Framework}

\author{Amir Abdolhosseinzadeh}
\affiliation{Department of Mechanical Engineering, Bogazici University, Bebek, 34342 Istanbul, Turkey}

\author{Ali Ghojavand}
\affiliation{COMMIT, Department of Physics, University of Antwerp, Groenenborgerlaan 171, B-2020 Antwerp, Belgium}
\affiliation{Physique Th\'eorique des Mat\'eriaux, Q-MAT, Universit\'e de Li\`ege, B-4000 Sart-Tilman, Belgium}

\author{Cem Sevik}
\affiliation{COMMIT, Department of Physics, University of Antwerp, Groenenborgerlaan 171, B-2020 Antwerp, Belgium}

\author{Milorad V. Milo\v{s}evi\'c}
\affiliation{COMMIT, Department of Physics, University of Antwerp, Groenenborgerlaan 171, B-2020 Antwerp, Belgium}

\author{Nazli Donmezer}
\email{nazli.donmezer@bogazici.edu.tr}
\affiliation{Department of Mechanical Engineering, Bogazici University, Bebek, 34342 Istanbul, Turkey}

\date{\today}

\begin{abstract}
Accurate characterization of thermal transport at small scales is becoming increasingly important with the evolution of ever shrinking micro-nano scale devices with increased performance. Traditional Fourier-based models fail to predict heat transport at scales comparable to the phonon mean free path. Kinetic Collective Model (KCM) introduced to model this behaviour has advantages such as incorporating realistic ab-initio-based phonon properties and easy integration to finite element solvers that makes multiscale modeling of complex geometries. This study investigates the performance of KCM in assesment of ballistic-diffusive thermal transport in realistic devices, AlGaN/GaN HEMTs with localized heating. The results of KCM simulations performed with realistic heat generation profile are compared with the results from phonon BTE Finite Volume Discrete Ordinates Method (FVDOM). First, for the validation of KCM solution framework, thickness-dependent thermal conductivity values predicted by this method have been compared with those obtained by an FDTR measurement study from the literature. 
The ability of KCM to model realistic device behavior was then evaluated by comparing it with FVDOM simulations. Both approaches accurately capture temperature distributions, with FVDOM offering enhanced resolution of directional and non-equilibrium effects, and KCM providing an efficient and reliable description of predominantly diffusive thermal transport. The comparison highlights the importance of selecting appropriate thermal models when studying localized heating and transport in nanoscale devices. Moreover, when temperature-dependent phonon properties are included in the KCM framework, the peak temperature decreases by 9\%, underscoring the importance of accounting for these effects.

\end{abstract}

\maketitle

\section{Introduction}
Localized hotspots observed in various micro and nano-scale devices during operation cause performance problems. When the size of the localized hotspot is comparable to the average mean free path of heat carriers, thermal transport is slowed down due to ballistic-diffusive thermal transport of heat carriers. This problem is observed in popular microelectronic devices such as AlGaN/GaN high-electron-mobility transistors (HEMTs) and metal–oxide–semiconductor field-effect transistors (MOSFETs) \cite{karim2025characterization, castellazzi2003hot}. To ensure reliable operation, optimize performance, and prevent premature failure under high-power operating conditions, accurate thermal characterization of these devices is critical.

Thermal transport models based on the Fourier diffusion equation fail to capture ballistic-diffusive thermal transport effects, leading to inaccurate thermal characterization. To accurately describe this behavior, transport of primary heat carriers in semiconductors, i.e. phonons, should be modeled. Researchers have modeled ballistic–diffusive heat transport at localized hotspots by numerically solving the phonon Boltzmann Transport Equation (BTE). Using gray and non-gray FVDOM \cite{donmezer2015impact,rao2025analysis} and Monte Carlo (MC) methods \cite{hua2019thermal}, they showed significant deviations from Fourier’s law, leading to increased thermal resistance and underestimation of hot-spot temperatures. 

Despite successfully demonstrating ballistic–diffusive effects in devices, the widespread application of these techniques remains limited due to their high computational cost, challenges in handling multiscale features, inability to incorporate temperature-dependent thermophysical properties, and reliance on oversimplified phonon approximations \cite{haziq2022challenges}. Recently, KCM approach, which integrates both kinetic and collective mechanisms of phonon transport, introduced as a robust alternative \cite{10.1098/rspa.2014.0371}. Unlike conventional numerical solutions of the phonon BTE, KCM incorporates realistic, ab initio–derived, temperature-dependent phonon properties, enabling a physically consistent formulation \cite{10.1098/rspa.2014.0371}. Moreover, its macroscopic form allows straightforward implementation in finite element solvers, facilitating efficient multiscale simulations of complex device geometries while significantly reducing computational cost \cite{beardo2021general}.

KCM decomposes thermal conductivity into two regimes: the kinetic regime, arising from the independent contributions of each phonon, and the collective regime, arising from phonon interactions. It combines microscopic phonon dynamics with macroscopic heat transfer behavior. It has been used in the past to examine the thermal size effects in thin films of some group-IV materials, diamond, GaAs, and GeTe \cite{de2014thermal,torres2017first, ghosh2020phonon}.  KCM has also been used to investigate thermal size effects induced by localized heat generation in the past. Beardo et al. \cite{beardo2022hydrodynamic} studied non-diffusive thermal transport in silicon with nano- and micro-scale heaters and found significant deviations from Fourier's law. More recently, Sun et al. \cite{sun2026heat} investigated the heat dissipation from nanoscale heat sources using a finite-volume scheme with non-uniform grids. Their predictions were validated against phonon BTE solutions. Despite these advances in modeling thermal size effects using the KCM framework, the incorporation of temperature-dependent phonon properties and the simulation of real devices with realistic heat-generation profiles derived from electrothermal models remain largely unexplored.

This study's primary objective is to use the KCM framework to examine ballistic-diffusive heat transport in localized hotspots of realistic electronic devices. First, to predict phonon properties, ab initio simulations are used, and the resulting thickness-dependent thermal conductivity is validated against FDTR measurement results. Then, a realistic heat generation profile obtained from an electrothermal device model is included in the simulation. The temperature distribution obtained from the KCM simulations at the localized hotspot area is compared with the FVDOM solution of the phonon BTE. Also, the effects of using temperature-dependent phonon properties in the model are examined. The accuracy and limitations of the KCM in simulating ballistic-diffusive heat transport in real-world high-power electronics are assessed using this methodology. 

\section{Methodology}
Kinetic Collective Model uses the linearized phonon BTE as the starting point. From this a Navier-Stokes-like hydrodynamic heat equation may be derived to describe hydrodynamic heat transport as \cite{sendra2021derivation}: 
\begin{equation} \label{eq: Final KCM}
\vec{q} = -\tau \frac{\partial \vec{q}}{\partial t} - \kappa \nabla T + \ell^2 \left[ \nabla^2 \vec{q} + \alpha' \nabla (\nabla \cdot \vec{q}) \right]
\end{equation}
where $\kappa$ is the bulk thermal conductivity, $\tau$ is the heat flux relaxation time, $l$ is the nonlocal length, and $\alpha'$ is a nonlocal coefficient. By using weights, these intrinsic size-independent coefficients can be determined. In KCM solution method, the previously mentioned transport equation (Eq.~(\ref{eq: Final KCM})) must be solved simultaneously with the energy equation defined as:  
\begin{equation}\label{eq: Energy simple}
c\frac{{dT}}{{dt}} + \nabla .q = \dot{Q}
\end{equation}

In Eq~(\ref{eq: Energy simple}), ${c}$ and ${\dot{Q}}$ represent specific heat and volumetric heat generation, respectively.

KCM predictions were compared with those obtained using gray FVDOM, a numerical solution of the phonon BTE under the gray and relaxation-time approximations \cite{abdolhosseinzadeh2024thermal}. Assuming uniform phonon mean free path and group velocity, this approach resolves directional energy transport by spatial and angular discretization. Previous studies have provided detailed formulations of the gray FVDOM \cite{abdolhosseinzadeh2024thermal,hua2016effective, donmezer2013multiscale, meydando2025laser}. This study uses FVDOM solely to evaluate KCM's ability to capture localized heating-induced thermal size effects. 

\begin{figure}
	\center
     \includegraphics[width=0.499\textwidth]{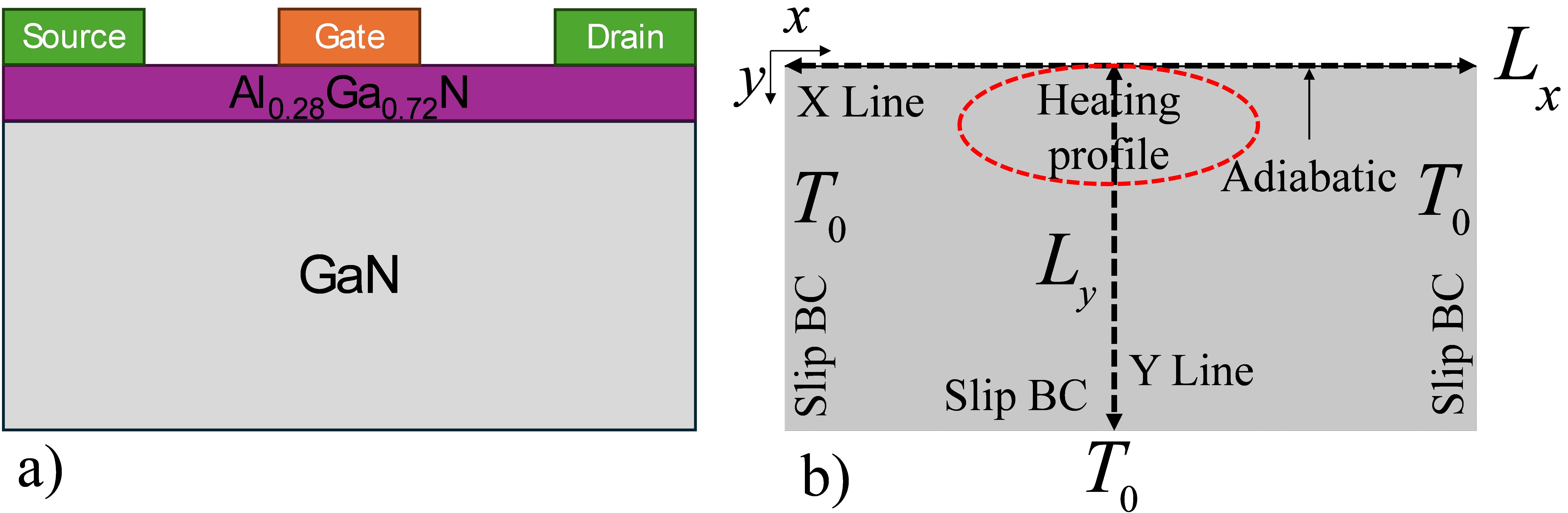}
	\caption{a) The schematic of the AlGaN/GaN HEMT used for the fully numerical simulations and b) the simplified model.}
	\label{fig: GaN device}
\end{figure}

To investigate the performance of KCM a representative AlGaN/GaN HEMT device shown in Figure~\ref{fig: GaN device}a is used. Figure~\ref{fig: GaN device}b shows device geometry and the cutlines along the x- and y-axes that are used to plot temperature distributions. Temperature boundary conditions are applied to the device's side boundaries. The normal and tangential components of the heat flux ($q_n$ and $q_t$) at the boundaries are defined as \cite{beardo2019hydrodynamic}:
\begin{equation}\label{eq: KCM BC} \left. {\begin{array}{*{20}{c}} {{q_t} = - Cl\nabla {q_t}.n}\\ {q.n = 0} \end{array}} \right\} \to BCs \end{equation}

When symmetry boundary conditions are used, the normal heat flux component ($q_n$) is zero, while when boundaries are prescribed, it corresponds to the total power of heat generation. For the tangential component, we apply a slip boundary condition, where $C$ depends on $p$, the fraction of phonons that undergo specular reflection at the boundary \cite{beardo2019hydrodynamic}. For this study, $p$ equals zero, representing fully diffusive boundary reflections. Additionally, volumetric heat generation is incorporated within the device, and an adiabatic condition is applied to the top boundary.

\begin{figure}
	\center
	\includegraphics[width=0.4\textwidth]{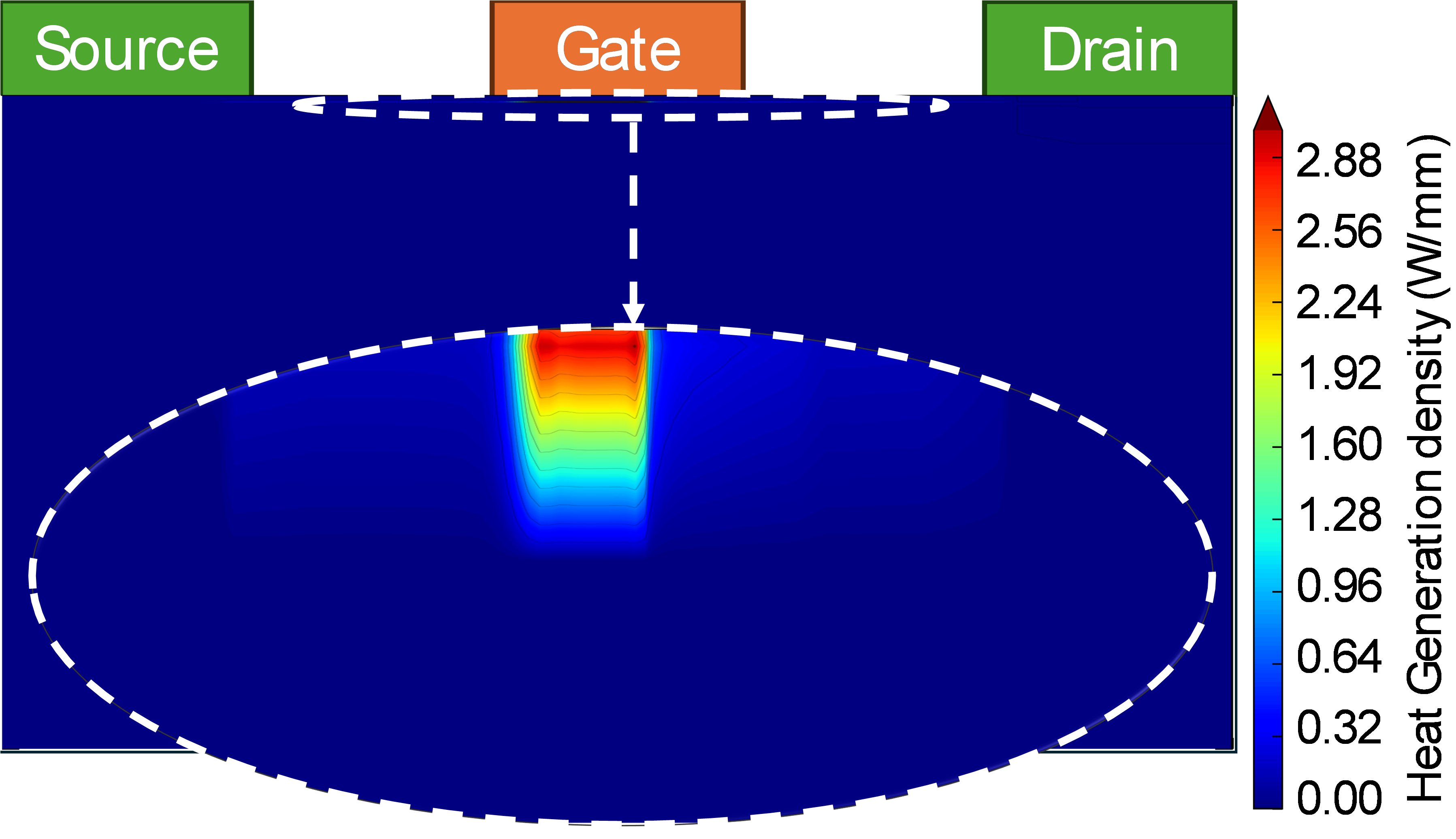}
	\caption{Schematic of the two-dimensional heat generation profile generated by electrothermal modeling \cite{dundar2019effects}, which is used for FEM simulations. For clarity, a magnified view is provided.}
	\label{fig: Heat Profile}
\end{figure}

For the simulations, a realistic heat generation profile derived from electrothermal simulation data in \cite{dundar2019effects} was used as the heat source illustrated in Figure~\ref{fig: Heat Profile}. Electrothermal simulations were conducted under DC conditions using Sentaurus TCAD. The device was initialized at 300~K with 4~$\Omega$ source/drain resistances and a Schottky gate barrier height of 1.48~eV. The simulations were performed at a power density of 4~W/mm under open-channel biasing ($V_G = 0$~V, $V_D = 6.5$~V).

The energy and transport equations (Eqs.~(\ref{eq: Final KCM}) and (\ref{eq: Energy simple}) were implemented in COMSOL Multiphysics using the software's built-in tools for boundary conditions and mesh generation. In parallel with this, the phonon BTE, taken after spatial discretization, was numerically solved by the FVDOM method \cite{abdolhosseinzadeh2024thermal}. To handle the discretized form of the phonon BTE, an iterative solver was developed in MATLAB.

\section{Results and Discussion}
\subsection{Temperature-Dependent Phonon Properties}
Predicting temperature-dependent phonon properties from ab initio simulations and examining their use in the modeling of KCM in the case of localized hotspots constitute the primary contribution of this study. For this purpose, the non-local length and bulk thermal conductivity required for the simulations are obtained using ab-initio simulations. Using DFT (VASP) and Phono3py, ab-initio simulations of thermal transport in wurtzite GaN were performed to capture both local and non-local heat transfer effects. The second and third-order interatomic force constants of GaN supercells were calculated with Phono3py after constructing and relaxing them with the GGA-PBE functional. Using these constants, the phonon BTE was solved under the relaxation time approximation, leading to phonon lifetimes, group velocities, and lattice thermal conductivity.  

\begin{figure}
\center
\includegraphics[width=0.45\textwidth]{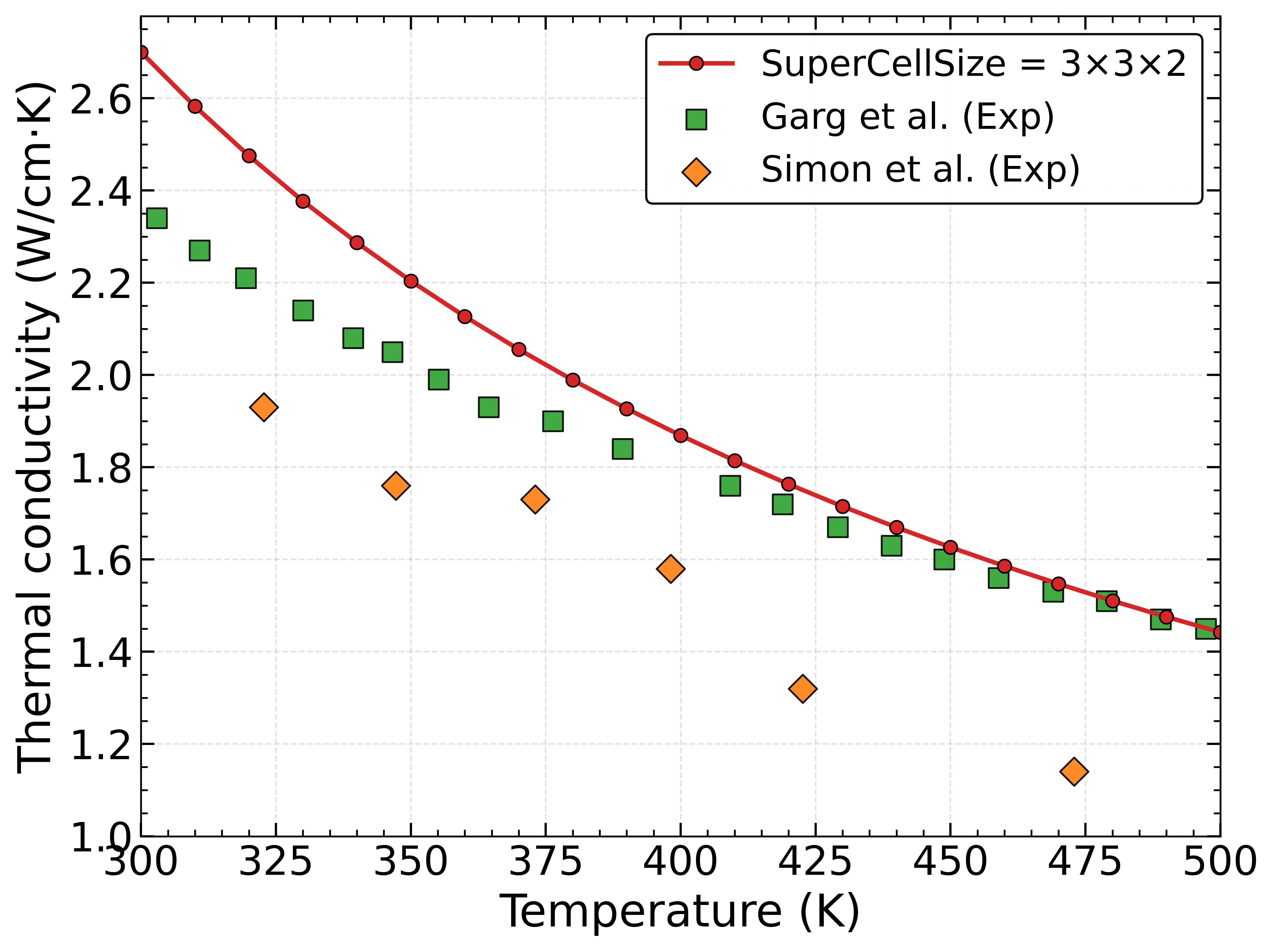}
\caption{Wurtzite GaN bulk thermal conductivity from this study using 3×3×2 super cell size compared with experimental literature data (Simon et al.~\cite{simon2014thermal}, Garg et al.~\cite{garg2018spectral}). }
\label{fig: Thermal conductivity}
\end{figure}

The bulk thermal conductivity of 273~W/m·K at 300~K predicted in this study agrees well with the similar theoretical study carried out by Hvazdouski et al. \cite{hvazdouski2022first}, 259~W/m·K with a 5\% difference. As illustrated in Figure~\ref{fig: Thermal conductivity}, this value is higher than the experimental results for bulk GaN. For ammonothermal crystals, this value is obtained between 164 and 196~W/m·K; for HVPE crystals, 224~W/m·K \cite{rounds2018thermal}; and time-domain thermoreflectance gives 200 ± 10~W/m·K \cite{zheng2019thermal}. Differences between the current theoretical study and the measurements can be attributed to scattering mechanisms that are unaccounted for in our ideal-crystal calculations. Experiments show that incorporating natural Ga isotope disorder decreases bulk thermal conductivity by about 15\% \cite{zheng2019thermal} and by about 13-40\% in theory \cite{dagli2019thermal,quan2021electric}, implying that considering the isotope effect alone can reduce our bulk thermal conductivity to about 230~W/m·K. The inclusion of impurities during growth, especially oxygen, reduces thermal conductivity further \cite{rounds2018thermal,simon2014thermal}. As these mechanisms are weak at high temperatures, their relative contributions will decrease with increasing phonon-phonon scattering, so our calculated value of 144~W/m·K at 500~K is consistent with the measurements \cite{garg2018spectral}.

\begin{figure}
\center
\includegraphics[width=0.45\textwidth]{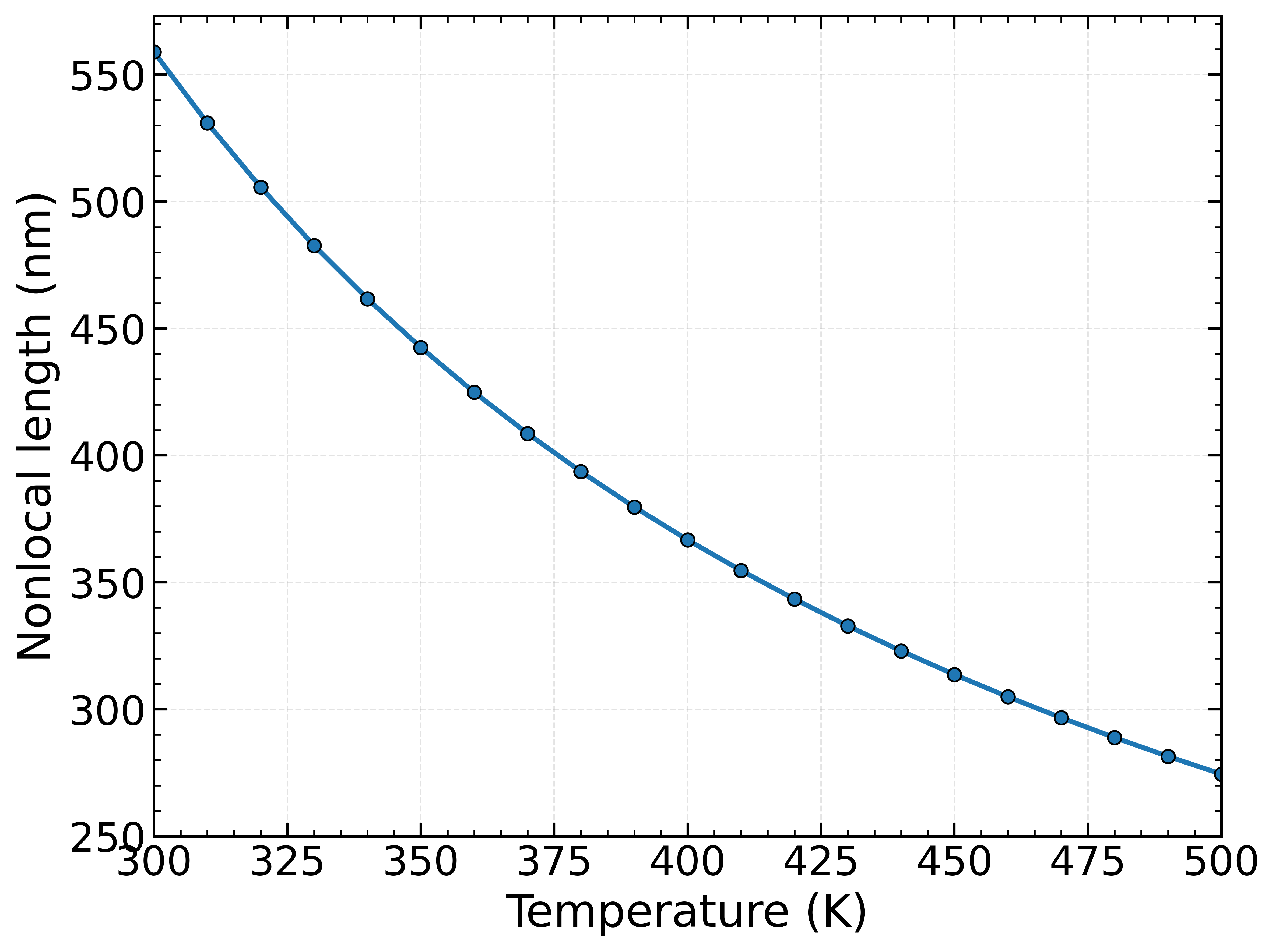}
\caption{Wurtzite GaN nonlocal length as a function of temperature from ab-initio simulations.}
\label{fig: Nonlocal}
\end{figure}

The non-local length obtained from the ab-initio simulations with varying temperature is also provided in Figure~\ref{fig: Nonlocal}. The nonlocal length decreased from about 557~nm at 300~K to 275~nm at 500~K, indicating weaker size effects at higher temperatures.

\subsection{Validation of FVDOM and KCM}
\begin{figure}
	\centering
\includegraphics[width=0.23\textwidth]{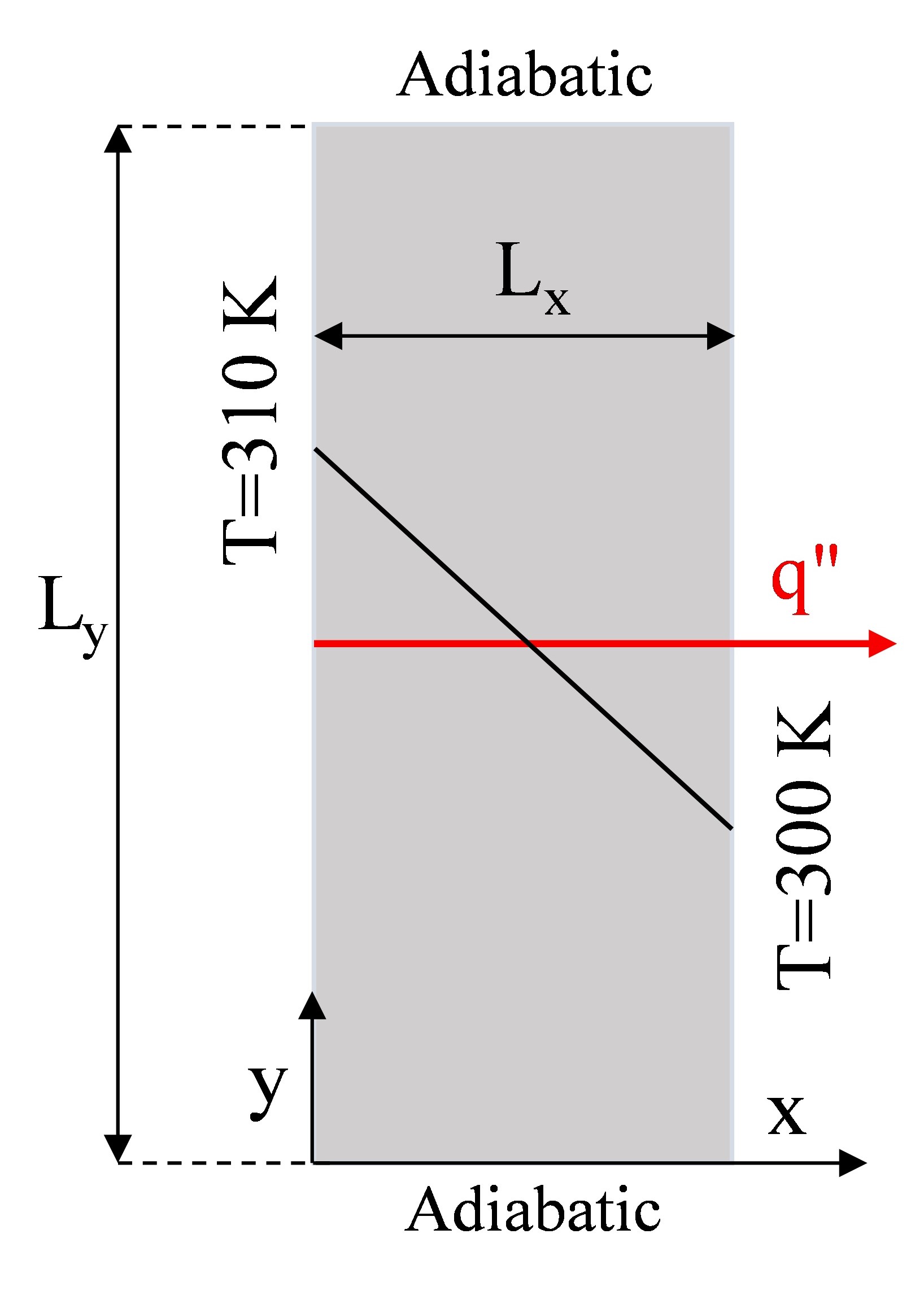}
	\caption{Schematic of the 2D model along with the boundary conditions used for investigating boundary-induced size effects.}
	\label{fig: Validation geometry}
\end{figure}

Before considering real device simulations with the heat-generation profile displayed in Figure~\ref{fig: Heat Profile}, we need to validate the applicability of our FVDOM and KCM methods for cases with boundary-induced size effects using the methodologies of our previous studies \cite{donmezer2013multiscale,meydando2025laser, chatterjee2020nanoscale}. In this case, thin-film thermal conductivity simulations were carried out using thermophysical characteristics obtained from DFT-based ab initio calculations, which included a bulk thermal conductivity of 273~W/m·K and a non-local length of 557~nm at 300~K. Then a two-dimensional model is developed as shown in Figure~\ref{fig: Validation geometry}.

To properly evaluate the reduced thermal conductivity, heat transport must be strictly limited to the x-direction. To achieve this, it is necessary to ensure that the heat flux remains uniform regardless of the y-value. An analysis of a GaN thin film with a thickness of 1~$\mu$m and varying heights revealed that the domain height must be at least ten times the film thickness to limit heat transfer in the y-direction. By imposing adiabatic boundary conditions at the top and bottom and varying the temperatures of the left and right boundaries, a uniform heat flux in the x-direction is generated.

The reduced thermal conductivity of any film thickness can be found using Fourier's law as follows:
\begin{equation}\label{eq: thin film conductivity}
{k_{tf}} =  - \overrightarrow {{q^{''}}} \frac{{{L_x}}}{{\Delta T}},
\end{equation}
where $\Delta T$ and ${L_x}$ represent the initial temperature difference applied in the x-direction and the thickness of the thin film, respectively. Additionally, the reduced heat flux, $\overrightarrow {{q^{''}}} 
$, is determined using:
\begin{equation}\label{eq: heat flux}
\overrightarrow {{q^{''}}}  = q_x^{''}\overrightarrow i  + q_y^{''}\overrightarrow j.
\end{equation}

\begin{figure}
	\centering
	\includegraphics[width=0.45\textwidth]{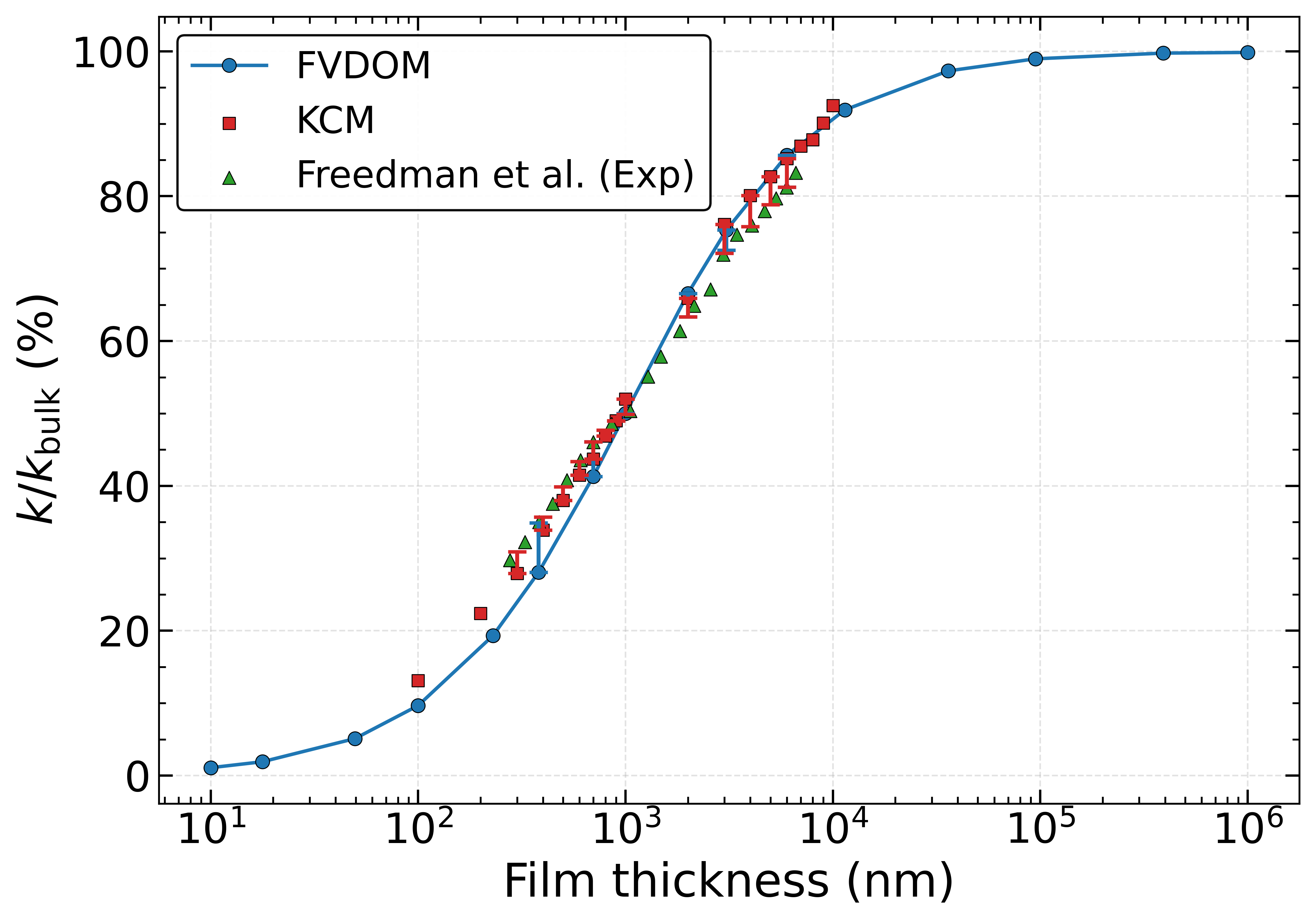}
	\caption{Non-dimensional thin film thermal conductivity of Wurtzite GaN obtained from the KCM and FVDOM simulations validated by the FDTR results of Freedman et al. \cite{freedman2013universal}.}
	\label{fig: FVDOM validation GaN}
\end{figure}

Using Freedman et al. data \cite{freedman2013universal}, the predicted thickness-dependent thermal conductivities were compared with experimental results from Frequency-Domain Thermoreflectance (FDTR) measurements (Figure~\ref{fig: FVDOM validation GaN}). Simulation results from both models were in good agreement with experimental trends over the 0.1–10~$\mu$m thickness range. The phonon mean free path may be responsible for slightly deviating results at intermediate thicknesses. As a result of this validation, ab-initio-derived properties and simulation frameworks can be utilized to further model the behavior of GaN HEMT devices.

\subsection{Real-Device Simulation}
\begin{figure}
\center
\includegraphics[width=0.45\textwidth]{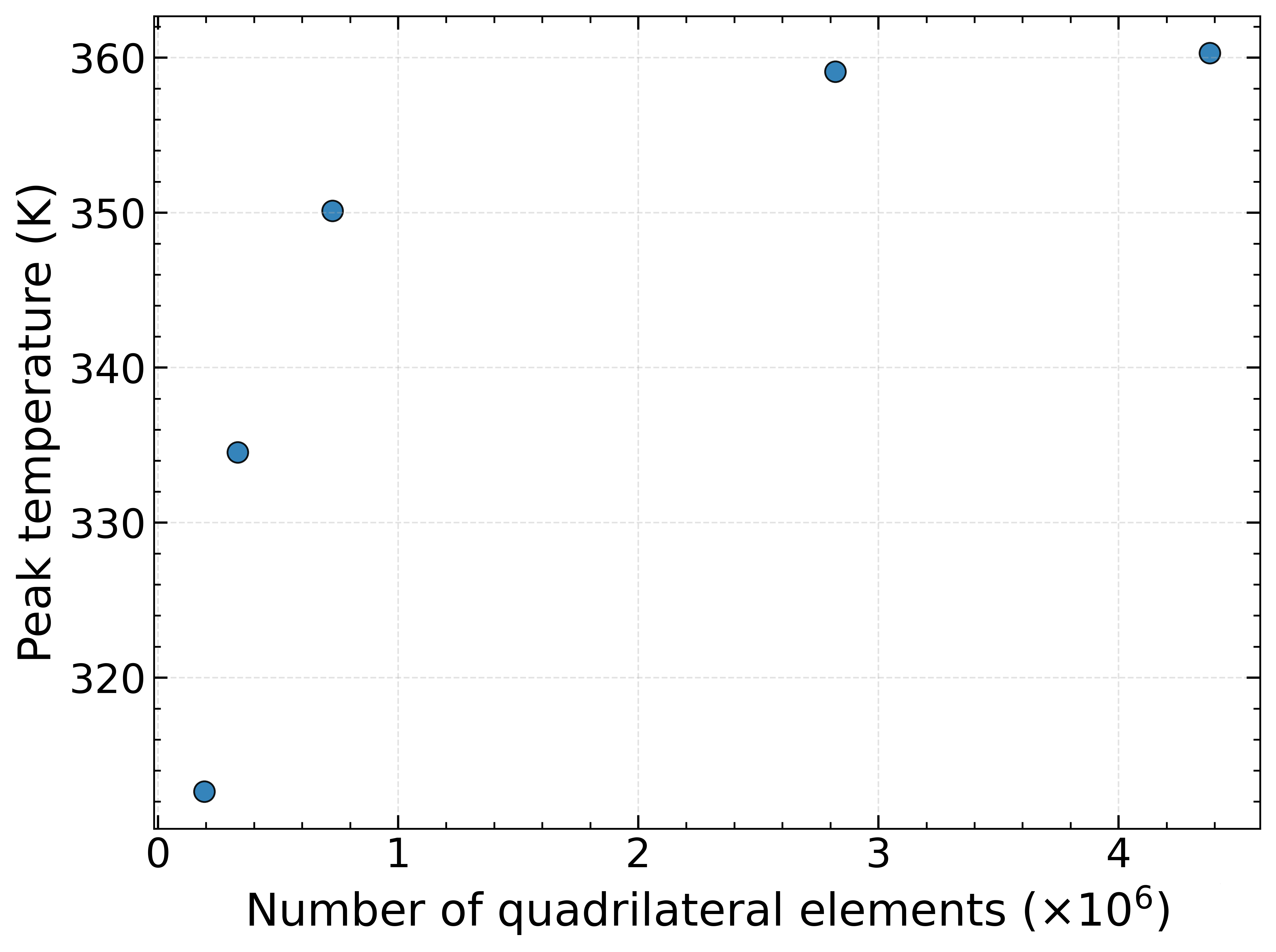}
\caption{Plot of peak temperature at the hotspot area obtained for each mesh structure for mesh independence analysis.}
\label{fig: Mesh}
\end{figure}

Once the KCM and FVDOM-based thickness-dependent thermal conductivity predictions are validated, the heating profile depicted in Figure~\ref{fig: Heat Profile} is used to explore the thermal size effects resulting from localized heating in a realistic GaN HEMT device. Mesh selections play a vital role in accurate simulations with KCM. Since angular discretization of phonon transport is eliminated in the KCM technique, the angular variations are limited by the spatial discretization. For mesh independence analysis, the peak temperature at the hotspot area is tracked. Starting from 10~nm, we reduced the element size to 2~nm to obtain results independent of mesh selection. Figure~\ref{fig: Mesh} shows the peak temperature for each number of quadrilateral mesh elements. As shown in this Figure, after the fourth trial, the results converge to a constant value, and this element size is used to create the mesh structure within the KCM domain. 

Details of the FVDOM mesh selection can be found in the previous studies  \cite{abdolhosseinzadeh2024thermal,donmezer2013multiscale,meydando2025laser}.  FVDOM requires significantly fewer spatial elements for mesh independence analysis, since it uses more discrete directions for angular discretizations. As a result of this balance between spatial coarseness and angular resolution, FVDOM achieves comparable accuracy with a coarser mesh, illustrating the trade-off between spatial and angular resolution. Numerical simulation details, including model geometry, material properties, and boundary conditions used for both methods, considering constant phonon properties, are listed in Table~\ref{tab:comparison of FVDOM and KCM setup}. 

\begin{table}
\caption{Model geometry, material properties, and boundary conditions used for real device simulation.}
\label{tab:comparison of FVDOM and KCM setup}
\centering
\Large
\renewcommand{\arraystretch}{1.3} 
\setlength{\tabcolsep}{4pt}

\resizebox{\columnwidth}{!}{%
\begin{tabular}{|>{\centering\arraybackslash}m{3cm}|
                >{\centering\arraybackslash}m{3.1cm}|c|c|}
\hline
\multicolumn{2}{|c|}{\textbf{Property list}} &
\multicolumn{2}{c|}{\textbf{Solution method}} \\
\cline{3-4}
\multicolumn{2}{|c|}{} &
\textbf{FVDOM} &
\textbf{KCM} \\
\hline

\multirow{2}{=}{\centering\textbf{Geometry model}}
& Length ($\mu$m) & 5.7 & 5.7 \\
\cline{2-4}
& Height ($\mu$m) & 3 & 3 \\
\hline

\multicolumn{2}{|>{\centering\arraybackslash}m{6.1cm}|}{\multirow{2}{=}{\centering\textbf{Boundary conditions}}} 
& Top boundary = adiabatic
& Top boundary = adiabatic \\
\multicolumn{2}{|c|}{} & & \& Eq.~(\ref{eq: KCM BC}) \\
\hline

\multirow{2}{=}{\centering\textbf{Material properties}}
& Nonlocal length = MFP~(nm) & 557 & 557 \\
\cline{2-4}
& Thermal conductivity~(W/m$\cdot$K) & 273 & 273 \\
\hline

\multicolumn{2}{|c|}{\textbf{Equations}}
& \cite{abdolhosseinzadeh2024thermal} & Eq.~(\ref{eq: Final KCM}) \& (\ref{eq: Energy simple}) \\
\hline

\multirow{2}{=}{\centering\textbf{Mesh details}}
& Quadrilateral & 171000 & 2820096 \\
\cline{2-4}
& Edge elements & -- & 7056 \\
\hline

\multicolumn{2}{|c|}{\textbf{$S_N$ quadrature set}}
& $S_8$~\cite{abdolhosseinzadeh2024thermal} & -- \\
\hline

\end{tabular}%
}
\end{table}

\begin{figure}
	\centering
	\includegraphics[width=0.499\textwidth]{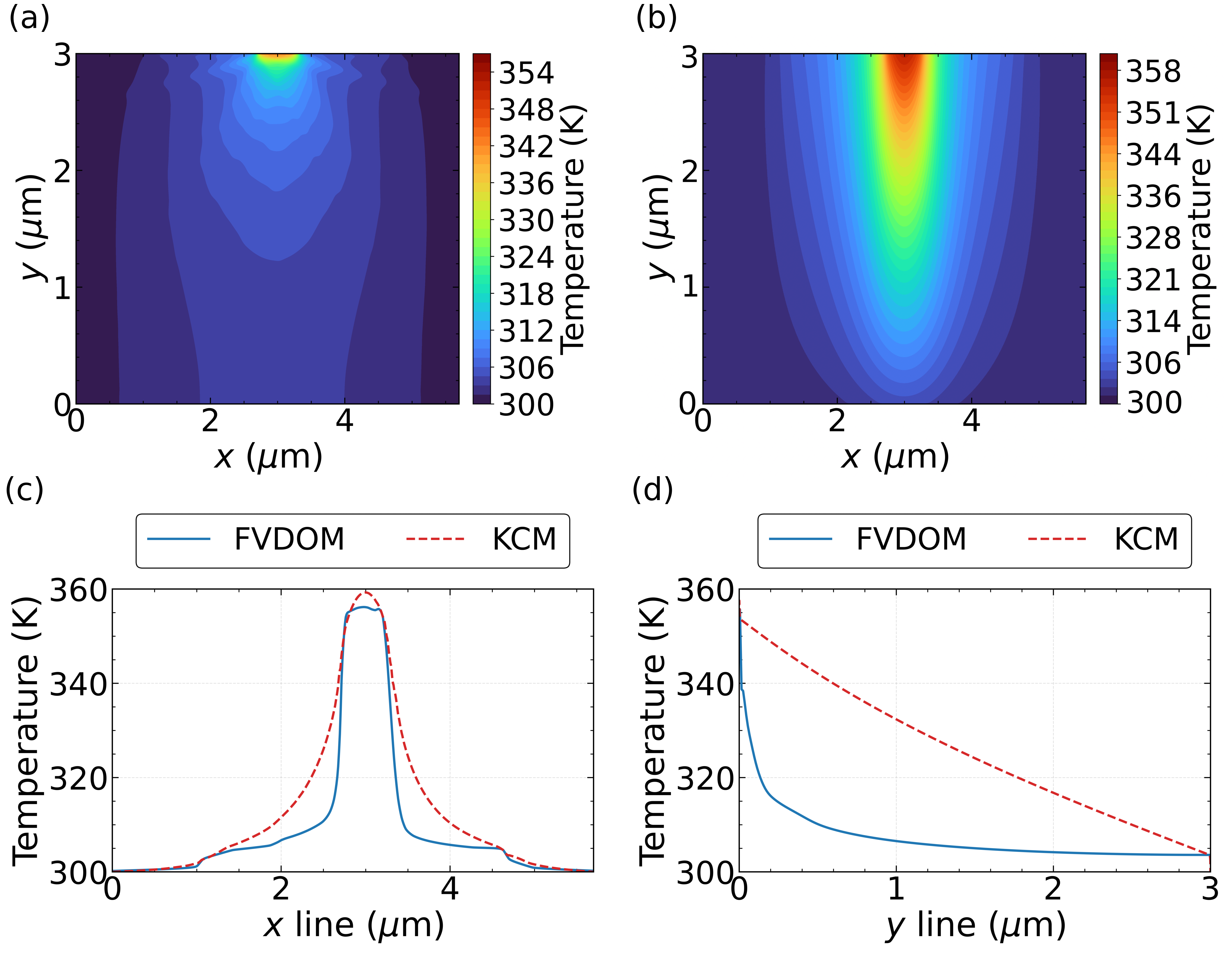}
	\caption{Temperature contours obtained using the realistic heating profile from (a) FVDOM and (b) KCM. Temperature distribution along (c) the X-line and (d) the Y-line, as indicated in Figure~\ref{fig: GaN device}.}
	\label{fig: temperature plot}
\end{figure}

Figures~\ref{fig: temperature plot}a and \ref{fig: temperature plot}b illustrate the temperature contours obtained from both models, highlighting localized heating near the heat source. Based on the FVDOM results, we observe more complex and anisotropic contours with steeper gradients, indicating directional and non-equilibrium transport sensitivity. KCM, on the other hand, produces smoother, more symmetric temperature distributions because of its focus on collective, diffusive phonon behavior. As shown in Figures~\ref{fig: temperature plot}c and \ref{fig: temperature plot}d, the temperature profiles are presented along both horizontal and vertical cutlines (represented by X Line and Y Line in Figure~\ref{fig: GaN device}b). In both methods, the maximum temperature near the heat source is identified (3 $\mu$m along the x-axis). KCM displays a smoother, broader profile, while FVDOM presents a sharper peak. Compared with KCM, FVDOM captures steeper temperature gradients along the y-axis, suggesting stronger nonlocal and boundary effects. Under identical conditions, KCM predicts a slightly higher peak temperature (360~K) than FVDOM (355~K). While both methods effectively capture the general temperature distribution, FVDOM better resolves directional and non-equilibrium effects, whereas KCM emphasizes diffusive transport characteristics. 

One of the main contributions of this study is the implementation of temperature-dependent phonon properties in the KCM model, enabling analysis of their influence on size effects under localized heating. Our KCM model can incorporate temperature-dependent thermal conductivity and the non-local length properties to more realistically describe thermal transport.   In this study, temperature-dependent phonon properties obtained from ab-initio simulations including thermal conductivity (Figure~\ref{fig: Thermal conductivity}) and non-local length (Figure~\ref{fig: Nonlocal}) were studied under the same boundary conditions and heating profile as the previous section.

\begin{figure}
	\centering
	\includegraphics[width=0.499\textwidth]{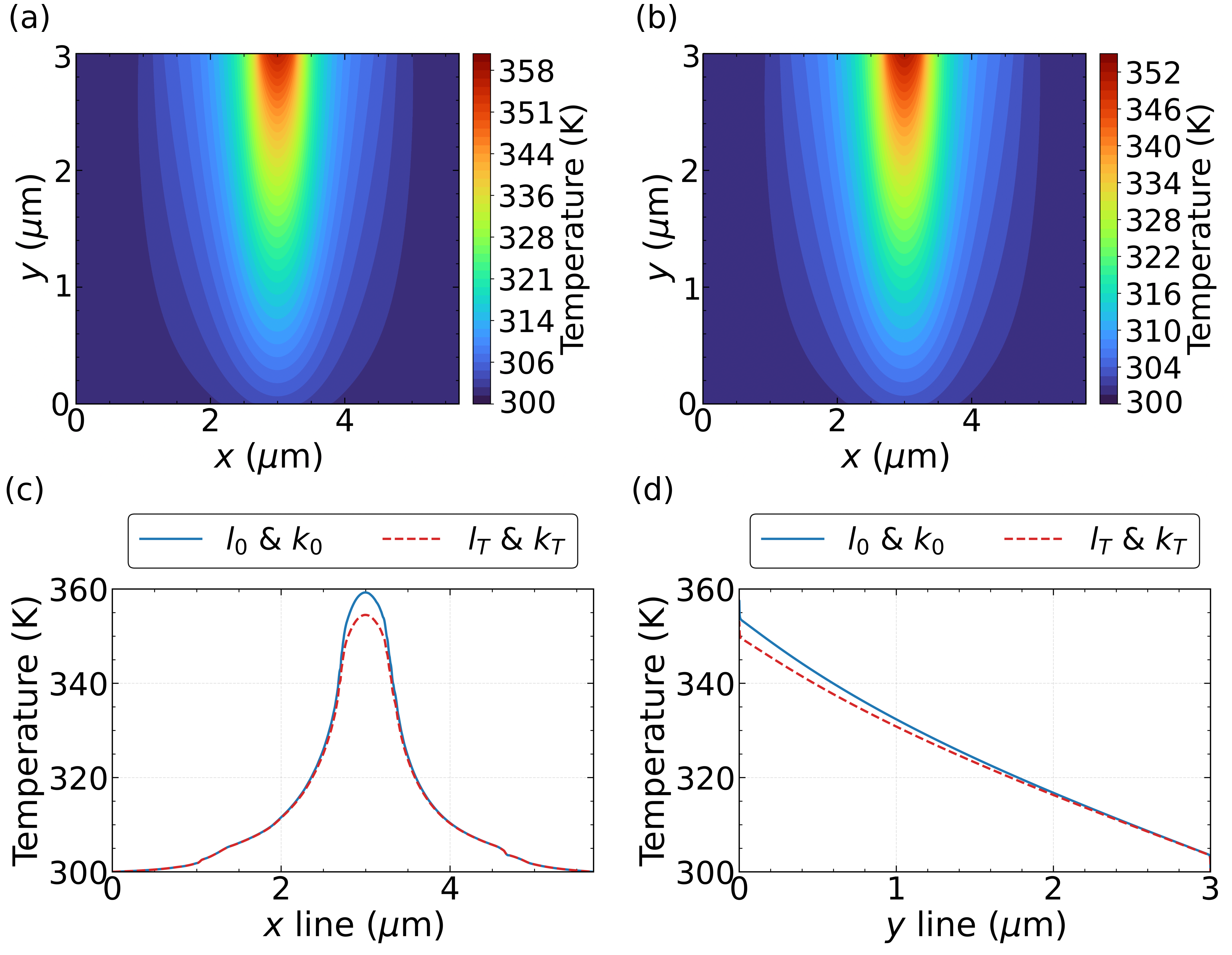}
	\caption{Temperature contours obtained from KCM solution with (a) constant and (b) temperature dependent properties. Temperature distribution along (c) the X-line and (d) the Y-line.} 
	\label{fig: temperature contour (const and dependent KCM)}
\end{figure}

Based on the simulation results in Figures~\ref{fig: temperature contour (const and dependent KCM)}a and \ref{fig: temperature contour (const and dependent KCM)}b, the peak temperature decreases from 360~K in the constant-property case to approximately 354.5~K when temperature dependence is considered. This reduction indicates improved heat spreading and the avoidance of overestimated localized heating. Temperature jumps along the X and Y-directions confirm non-equilibrium transport effects, as shown by Figures~\ref{fig: temperature contour (const and dependent KCM)}c and \ref{fig: temperature contour (const and dependent KCM)}d ($l_0$ and $k_0$ represent using constant phonon properties at 300~K, and $l_T$ and $k_T$ represent using the temperature-dependent phonon properties for the simulations), where differences are greatest near the hotspot and minimal farther away. The incorporation of temperature-dependent phonon properties improves the physical accuracy of KCM simulations, particularly under high heat-flux conditions. 

Lastly, thermal spreading resistance, a crucial parameter for evaluating size-dependent heat transfer, was examined using KCM and FVDOM methods as well as a semi-empirical model developed earlier in our study in order to estimate the effectiveness of numerical methods of the current study \cite{abdolhosseinzadeh2024thermal}. The total thermal spreading resistance is defined and determined by using the maximum temperature as the most critical condition. This resistance is computed using the FVDOM and KCM results ($R = {R_{FVDOM, KCM}}$) for the current given problem. Using the formulation described in detail in our previous work, the localized heating resistance can be calculated from the KCM and FVDOM frameworks \cite{abdolhosseinzadeh2024thermal}. 

A semi-empirical relation based on the FVDOM solution of phonon BTE for the localized heating resistance was previously derived through regression analysis, quantifying its dependence on the geometrical parameters \cite{abdolhosseinzadeh2024thermal}. Using the derived semi-empirical relation, along with KCM and FVDOM solutions, this study estimated the localized heating resistance and compared the predictions with values reported in the literature \cite{hua2019thermal}. These results are summarized in Table~\ref{tab:thermal_resistance results}. 

\begin{table}[]
\centering
\caption{Comparison of localized  resistance obtained from KCM and FVDOM simulations and previously obtained semi-empirical relations \cite{hua2019thermal,abdolhosseinzadeh2024thermal}.}
\label{tab:thermal_resistance results}
\renewcommand{\arraystretch}{1.1}
\setlength{\tabcolsep}{5pt}
\begin{tabular}{lc}
\toprule
\textbf{Method} & \textbf{Localized Resistance} \\
\midrule
Fourier Simulation                   & 1.00 \\
FVDOM Simulation                     & 1.42 \\
KCM Simulation                       & 1.40 \\
Semi-Empirical Relation~\cite{abdolhosseinzadeh2024thermal} & 1.34 \\
Literature Prediction~\cite{hua2019thermal}    & 1.31 \\
\bottomrule
\end{tabular}
\end{table}

As shown in this Table, Fourier-based solutions underestimate localized thermal resistance because they fail to account for heating-induced size effects. The FVDOM method, on the other hand, predicts the highest resistance, while semi-empirical relations based solely on Knudsen numbers also show limitations. Due to the assumption of semi-infinite domains with negligible phonon-boundary scattering, these simplified models underestimate thermal resistance at confined or micro- and nanoscale locations.

Advanced techniques such as the KCM and FVDOM methods break down total resistance into Fourier, boundary, and localized heating-induced size-effect components and account for important physical factors, including ballistic transport and phonon-boundary scattering. In systems where boundary effects limit lateral heat dissipation, this leads to more precise and generally higher resistance predictions. For realistic micro- and nanoscale thermal system design, full-domain simulations and physics-based decomposition techniques are therefore more reliable. However, when the domain dimensions are at least an order of magnitude greater than the phonon mean free path, semi-empirical relations might still yield accurate estimates, negating the need for complicated Boltzmann transport equation simulations.

\section{Conclusion}
In summary, our primary objective of this study is to examine KCM's ability to assess ballistic-diffusive thermal transport in realistic devices, AlGaN/GaN HEMTs with localized heating, by comparing the predicted results with those obtained from the FVDOM solution of phonon BTE. Since the KCM model eliminates angular discretization of phonon transport, the accuracy of the solution is determined solely by spatial discretization of x and y directions, which requires a large number of mesh elements, increasing the computational cost and memory usage significantly. Incorporating temperature-dependent phonon properties into the KCM model enables a more realistic analysis of size effects under localized heating. Compared with constant-temperature properties, simulation results indicate a reduction in peak temperature at the hotspot area. As a result, temperature-dependent phonon properties enhance the physical accuracy of KCM simulations, particularly under high heat flux conditions, by reducing localized overheating and promoting a more realistic heat distribution.

Comparing FVDOM and KCM simulations for the AlGaN/GaN HEMT device reveals distinct thermal transport characteristics. The FVDOM provides superior spatial resolution, capturing non-equilibrium and directional heat transport near hotspots. KCM provides a smoother, more diffusive temperature distribution, resulting in a higher predicted peak temperature - approximately 9\% higher than FVDOM - which indicates lower heat dissipation efficiency. So, the results of this comparison emphasize the importance of selecting an appropriate thermal model for representing localized heating and transport mechanisms in nanoscale devices.

\begin{acknowledgments}
This work was supported by the Bogazici University Scientific Research Projects (BAP) organization’s funding (Grant No: 19906) and partially supported by the Scientific and Technological Research Council of Turkey (TUBITAK) funding (Grant No: 119F049) and the Research Foundation-Flanders (FWO).
\end{acknowledgments}

\bibliography{cas-refs}

\end{document}